\documentclass[journal]{new-aiaa}
\usepackage[utf8]{inputenc}
\usepackage{textcomp}
\usepackage{graphicx}
\usepackage{amsmath}
\usepackage[version=4]{mhchem}
\usepackage{siunitx}
\usepackage{algorithmic}
\usepackage{algorithm}
\usepackage{longtable,tabularx}
\usepackage{cleveref}
 \newtheorem{theorem}{Theorem}
 
\usepackage{diagbox}
\usepackage{bm}

\title{Accelerating adjoint-based sensitivity analysis of chaotic flows through a hybrid stabilized march approach}

\author{Pranshul Thakur \footnote{PhD Candidate, Department of Mechanical Engineering, McGill University, Montreal, Quebec, Canada.} and Siva Nadarajah\footnote{Professor, Department of Mechanical Engineering, McGill University, Montreal, Quebec, Canada, and AIAA Associate Fellow.}}
\affil{Department of Mechanical Engineering, McGill University, Montreal, Quebec, Canada, H3A 0C3}

\begin{document}

\maketitle

\begin{abstract}
Conventional approaches to adjoint-based sensitivity analysis yield unbounded sensitivities in the presence of chaotic flows. To compute accurate chaotic sensitivities, shadowing-based approaches have been gaining traction. The least-squares shadowing (LSS) is a popular approach to that end, and the cost of LSS has been reduced significantly through the non-intrusive least-squares shadowing (NILSS) and the stabilized march approaches. While the stabilized march approach has been proven to converge to the correct sensitivity, it requires computing the adjoint unstable subspace before commencing the algorithm. On the other hand, the NILSS does not have that requirement, as it finds the shadow trajectory through an additional overhead of a least-squares minimization. The current work develops a hybrid of the stabilized march and NILSS, allowing a few modes to be solved through least-squares minimization while computing the remaining through the stabilized march. This reduces the size of the KKT system for least-squares minimization, while yielding accurate sensitivities. If $n_u$ is the dimension of the unstable subspace, $n$ is the dimension of the system, and $K$ is the number of checkpoints, then the cost of the stabilized march to solve for the coefficients of the modes scales as $\mathcal{O}\left(Kn_u^2\right)$, while the cost of the NILSS approach scales as $\mathcal{O}\left(4N_{\text{iter}}Kn_u^2\right)$, where $N_{\text{iter}}$ is the number of linear solves of the KKT system, with the hybrid approach lying between them. On the other hand, the cost of the LSS is $\mathcal{O}\left(n/n_u \times n_{\text{steps per segment}}\right)$ times the cost of NILSS, where $n_{\text{steps per segment}}$ is the number of time steps between two checkpoints. Using the test cases of a one-dimensional chaotic PDE and three-dimensional turbulent flow over a cylinder, we compare the computational time and memory of computing the coefficients of the adjoint solution with different number of modes being used for stabilized march and least-squares minimization.      
\end{abstract}

\section*{Nomenclature}

{\renewcommand\arraystretch{1.0}
\noindent\begin{longtable*}{@{}l @{\quad=\quad} l@{}}
$u$  & solution state of a governing equation \\ 
$\Lambda$ & Attractor of the dynamical system \\
$f$& Right hand side of the governing equation $\frac{\partial u} {\partial t} = f(u,s)$ \\
$s$ & Design parameter for sensitivity analysis \\
$J$ & Functional or scalar quantity of interest. \\
$\bar{J}$ & Time-averaged functional. $\bar{J} = \lim_{T\to\infty}\frac{1}{T}\int_0^TJ(u,s)dt$ \\
$n$ & Dimension of the state vector $u$ \\
$n_u$ & Dimension of the unstable subspace. $n_u\leq n$.
\end{longtable*}}

\addtocounter{table}{-1}

\section{Introduction}
\lettrine{A}{djoint}-based sensitivity analysis is used to efficiently compute gradients when the number of design parameters is large. Classical adjoint-based optimization approaches have been well-established for steady flows, and have been used for aerodynamic shape optimization \cite{jameson_adjoint_optimization} and goal-oriented mesh adaptation \cite{corrigan_et_al_2019,zahr1,thakur_nadarajah_jcp,fidkowski_darmofal_2011,inriagoaloriented,dolejsigoal1}. However, the conventional approaches yield unbounded sensitivities in the presence of chaotic/turbulent flows, due to the butterfly effect \cite{lea_e_al_2000}. Positive Lyapunov exponents in chaotic flows result in small perturbations causing trajectories to diverge exponentially. An important question then is whether the sensitivities exist mathematically for chaotic flows. For uniformly hyperbolic chaotic flows, Ruelle \cite{ruelle_diff_of_srb} has established the differentiability of the ensemble average of a functional, which is the same as the time-averaged functional for ergodic systems.

To address the issue of computing accurate and bounded sensitivities for chaotic flows, several approaches have been developed in the past. The ensemble adjoint approach of Lea et al. \cite{lea_ensemble_adjoint, lea_e_al_2000} computed chaotic sensitivities by computing conventional adjoint solutions over short trajectories and taking the ensemble average of the resulting short-window sensitivities. This approach is proven to converge to the correct sensitivity, albeit at a rate similar to or lower than that of the Monte Carlo approach \cite{wang_ensemble_adjoint}. Approaches using the unstable periodic orbit \cite{lasagna_upo,lasagna_periodic_shadowing} and the discontinuous periodic orbit \cite{hicken_chaos} have also been developed. The unstable periodic orbit (UPO) finds a periodic orbit in the chaotic flow, and the resulting sensitivity of the periodic orbit is accurate for ergodic systems. The time-averaged functional is efficiently computed since the period of the orbit is known, and one does not need to use arbitrarily large integration times. The discontinuous periodic orbit (DPO) \cite{hicken_chaos} utilizes the idea of the UPO, but allows the initial and the final solutions to be different, with an added vector denoting the discontinuity. The approach is a regularized method to compute the sensitivity, and the test cases show promising results. In the literature on dynamical systems, the shadowing lemma \cite{anosov_shadowing,bowen_shadowing} proves that, for a trajectory of a uniformly hyperbolic dynamical system, the perturbed dynamical system has a trajectory that shadows the original trajectory. Using the idea from the shadowing lemma, Wang et al. \cite{wang_2013,wang_lss} developed a method of linearizing about the shadow trajectory, in which a least-squares minimization problem is solved. The approach is provably convergent to the correct sensitivity for uniformly hyperbolic systems. Since the resulting LSS system is large for problems with a large number of degrees of freedom, the non-intrusive least squares shadowing (NILSS) \cite{nilss, nilsas} was developed, which solves the least-squares problem of LSS on a lower-dimensional unstable subspace. The adjoint of the least-squares shadowing has also been developed, and it was proven in \cite{thakur_nadarajah_lss} that the adjoint solution to the LSS exists, is unique, and is bounded. It was also shown that the boundary conditions of the adjoint LSS do not impact the rate of convergence of the adjoint LSS scheme \cite{thakur_nadarajah_lss}. Using the fact that the adjoint of LSS yields correct sensitivities irrespective of the adjoint boundary conditions, a stabilized march approach \cite{thakur_nadarajah_stabilized} was developed, which solves a boundary value problem instead of the least-squares minimization. The stabilized march approach is computationally efficient compared to the standard LSS or NILSS approaches, since it eliminates the need to solve a space-time linear KKT system. Instead, it solves a sequence of triangular systems using backward substitution, making the computation of chaotic sensitivities tractable for cases with a large number of degrees of freedom and long final times.  

The stabilized march approach, however, requires computing a good approximation of the unstable subspace before commencing the marching algorithm. The convergence of the various Lyapunov subspaces depends on the magnitude of the Lyapunov exponents. For subspaces with Lyapunov exponents of lower magnitude, obtaining the subspaces could be computationally expensive as one needs to evolve a homogeneous equation for a longer time. On the other hand, the NILSS has a better capability of dealing with the approximations in the unstable subspace, as it solves a minimization problem. Even if the initial guess of the unstable subspace at terminal time is not accurate, the NILSS approach is robust and is able to compute accurate sensitivities, due to the minimization of the norm of the adjoint solution. Considering this benefit of NILSS, the current work develops a hybrid approach of NILSS and stabilized march.

To the authors' knowledge, this work introduces the first hybrid methodology that combines stabilized marching~\cite{thakur_nadarajah_stabilized} and least-squares shadowing~\cite{nilsas,nilss} within a unified adjoint framework for sensitivity analysis of chaotic flows. Rather than treating all unstable directions uniformly, the proposed method exploits the Lyapunov-spectrum structure by solving rapidly convergent modes through stabilized marching while confining least-squares optimization to the slowly convergent modes, thereby fundamentally reducing the dimension of the optimization problem. We further prove that the resulting hybrid formulation retains convergence to the correct shadowing sensitivity at substantially lower computational cost and memory requirements than conventional NILSS/NILSAS approaches. The proposed hybrid framework brings practical adjoint sensitivity analysis of chaotic flows significantly closer to realization and opens a viable pathway toward gradient-based design optimization using large-eddy simulation (LES).

The outline of the paper is as follows: In \Cref{sec:conventional_tangent_adjoint}, we review the conventional tangent and adjoint approaches for sensitivity analysis, which work well for non-chaotic problems but fail for chaotic/turbulent flows. Next, in \Cref{sec:review_lss_nilss}, we review the LSS \cite{wang_lss} and the NILSS \cite{nilss,nilsas} methods to compute sensitivities of the chaotic flow. In \Cref{sec:adjoint_of_lss}, we review the basic results of the adjoint of LSS from \cite{thakur_nadarajah_lss}, followed by the stabilized march approach in \Cref{sec:stabilized_march}. In \Cref{sec:hybrid_stabilized_march}, we develop a hybrid of the stabilized march and the NILSS approaches for computing the adjoint solution of chaotic flows and provide an algorithm for implementation. We also review the operation counts of computing the coefficients of the modes through various approaches in \Cref{subsec:computational_cost}. Finally, in \Cref{sec:numerical_test_cases}, we present numerical test cases for computing sensitivities using the hybrid approach and compare the CPU times and the memory required when using different optimization modes.       

\section{Conventional tangent and adjoint approach to sensitivity analysis}
\label{sec:conventional_tangent_adjoint}
Consider the dynamical system:
\begin{equation}
    \label{eq_primal}
    \frac{\partial{u}}{\partial t} = f(u,s), \qquad u(0) = u_0,
\end{equation}
where $u: [0 \;T] \to \mathbb{R}^n$ is the solution, $f: \mathbb{R}^n \times \mathbb{R} \to \mathbb{R}^n $ is the right hand side and $s \in \mathbb{R}$ is the design variable. We assume that the solution $u(t)$ to \cref{eq_primal} exists for $t\in [0 \;\infty)$. The discussion below also holds for the cases where the design variable $s$ is a vector, but we consider $s$ to be a scalar here for simplicity. We consider the functional $J: \mathbb{R}^n \times \mathbb{R} \to \mathbb{R}$, and the time-averaged functional $\bar{J}$:
\begin{equation}
    \label{eq_average_functional}
    \bar{J} = \lim_{T\to\infty}\frac{1}{T} \int_0^T J(u,s) dt.
\end{equation}

In order to compute the sensitivity $\frac{d\bar{J}}{ds}$, the conventional tangent equation can be solved:
\begin{equation}
\label{eq:conventional_tangent}
    \frac{dv}{dt} = f_uv + f_s,\qquad v(0) = 0.
\end{equation}
and then the sensitivity is computed using the equation 

\begin{equation}
    \frac{d\bar{J}}{ds} = \lim_{T\to\infty}\frac{1}{T} \int_0^T \left(J_u v + J_s\right) dt.
\end{equation}
In other words, one assumes that the design parameter $s$ has been perturbed, while the initial condition $u_0$ remains the same. 

The adjoint approach to sensitivity analysis uses the adjoint solution $\psi$, computed by solving
\begin{equation}
\label{eq:conventional_adjoint}
    \frac{d\psi}{dt} + f_u^*\psi + J_u = 0,\qquad \psi(T) = 0,
\end{equation}
with the sensitivity
\begin{equation}
     \frac{d\bar{J}}{ds} = \lim_{T\to\infty}\frac{1}{T} \int_0^T \left(\psi^Tf_s + J_s\right) dt.
\end{equation}

While the conventional tangent and adjoint approaches \Cref{eq:conventional_tangent,eq:conventional_adjoint} yield accurate sensitivities for non-chaotic flows, the tangent and the adjoint solutions diverge to infinity for chaotic flows. The resulting sensitivity also diverges to infinity \cite{lea_e_al_2000}. On the other hand, the true sensitivity
\begin{equation}
    \label{eq:true_sensitivity}
    \frac{d\bar{J}}{ds} = \lim_{\delta s \to 0} \frac{\bar{J}(s+\delta s) - \bar{J}(s)}{\delta s}
\end{equation}
exists and is bounded for hyperbolic chaotic systems \cite{ruelle_diff_of_srb}. Hence, it is of interest to be able to compute bounded and accurate sensitivities for chaotic flows. The next section reviews a few approaches in the literature, which form a basis of the current work.

\section{Review of the least squares shadowing (LSS) and the non-intrusive least-squares shadowing (NILSS) approaches}
\label{sec:review_lss_nilss}
Perturbing the parameter $s \to s+\delta s$ perturbs the dynamical system. According to the shadowing lemma, \cite[Theorem 18.1.2]{katok_dynamical_system}, \cite{bowen_shadowing,anosov_shadowing,pilyugin_shadowing}, there is an initial condition $\tilde{u}(0)$ and a time transformation $\tau(t,s)$ such that the trajectory $\tilde{u}(t)$ of the perturbed system,
\begin{equation}
    \label{eq:perturbed_eq}
    \frac{d\tilde{u}}{d\tau} = f(\tilde{u}(\tau), s+\delta s), \qquad \tilde{u}(0) = \tilde{u}_0
\end{equation}
shadows the reference trajectory $u(t)$ $\forall t\geq 0$ for sufficiently small perturbations $\delta s$. Linearizing the primal system \cref{eq_primal} with respect to the shadow trajectory, and linearizing the temporal transformation as $\frac{d\tau}{dt} = 1 + \eta(t)\delta s$ yields \cite{wang_lss}
\begin{equation*}
    \frac{d \delta u}{dt} = f_u \delta u + f_s \delta s + \eta f \delta s
\end{equation*}
or 
\begin{equation}
      \label{eq:linearized_eq}
    \frac{d v}{dt} = f_u v + f_s + \eta f,
\end{equation}
where $v = \frac{du}{ds}$. The shadowing direction can be found by solving the following least-squares minimization problem \cite{wang_lss}:
\begin{equation}
    \label{eq:LSS_minimization}
    \begin{aligned}
        & \min_{v,\eta} & & \frac{1}{2}\int_0^T v^Tv + \alpha^2 \eta^2 dt \\
        & \textrm{s.t.} & & \frac{d v}{dt} = f_u v + f_s + \eta f,
    \end{aligned}
\end{equation}
with $\alpha^2 \in \mathbb{R}^+$. Note that \cref{eq:LSS_minimization} does not specify an initial condition. Instead, it solves an optimization problem to find a trajectory. The sensitivity of the functional \cref{eq_average_functional} can then be computed as \cite{wang_lss}:
\begin{equation}
\label{eq:functional_sensitivity}
    \frac{d \bar{J}}{ds} = \frac{1}{T} \int_0^T J_u v + J_s + \eta(J-\bar{J}) dt.
\end{equation}

Note that solving \Cref{eq:LSS_minimization} involves solving a linear system of size $n \times n_\text{time steps}$, which is expensive and requires significant memory for systems with large degrees of freedom. In order to reduce the size of the KKT system, the non-intrusive least squares shadowing approach (NILSS) \cite{nilss} performs minimization in the unstable subspace. Let $n_u$ be the dimension of the unstable subspace of the dynamical system and $W(t) \in \mathbb{R}^{n \times n_u}$ be a matrix whose columns span the unstable subspace at time $t$ and which satisfies the homogeneous tangent equation $\frac{dW}{dt} = f_u W$. Expressing the tangent solution as $v(t) = v^*(t) + Wa$, where $v^*$ is the conventional tangent equation given by \Cref{eq:conventional_tangent}, the shadowing direction $v(t)$ can be found through the minimization problem \cite{nilss}:
\begin{equation}
\label{eq:nilss}
    \min_{\text{w.r.t. }a}  \frac{1}{2}\int_0^T \left(v^*(t) + Wa \right)^T\left(v^*(t) + Wa \right)dt.
\end{equation}
Note that \Cref{eq:nilss} is similar to the LSS minimization \Cref{eq:LSS_minimization}, with the difference that the minimization problem is now being solved for $a$, which has the dimension of the unstable subspace. In order to prevent the growth of the round-off errors, NILSS performs QR decompositions after certain time intervals \cite{nilss}. Similarly, the adjoint NILSS approach \cite{nilsas} expresses the adjoint solution as $\psi(t) = \psi^*(t) + \bar{W}a$, where $\psi^*(t)$ satisfies the conventional adjoint \Cref{eq:conventional_adjoint} and the columns of $\bar{W}$ span the adjoint unstable subspace. The adjoint solution is then obtained through the minimization problem \cite{nilsas}:
\begin{equation}
\label{eq:nilsas}
\begin{aligned}
        \min_{\text{w.r.t. }a}  \frac{1}{2}\int_0^T \left(\psi^*(t) + \bar{W}a \right)^T\left(\psi^*(t) + \bar{W}a \right)dt \\
        \text{s.t. } \int_0^T \left(\psi^*(t) + \bar{W}a\right)^Tf dt = 0.
\end{aligned}
\end{equation}

\section{Adjoint of the least squares shadowing}
\label{sec:adjoint_of_lss}
The current section summarizes the results on the adjoint of the LSS obtained in \cite{thakur_nadarajah_lss}. Solution to the LSS minimization problem \Cref{eq:LSS_minimization} can be obtained by formulating the Lagrangian, $$\mathcal{\tilde{L}}(v,\eta,w) = \frac{1}{2}\int_0^T v^Tv + \alpha^2 \eta^2 dt - \int_0^T w^T\left(\frac{d v}{dt} - f_u v - f_s - \eta f \right) dt,$$ and identifying $(v,\eta,w)$ such that the variation of $\mathcal{\tilde{L}}$ with respect to arbitrary perturbations $\delta v$, $\delta \eta$ and $\delta w$ vanishes. This yields \cite{wang_lss}:
\begin{equation}
\label{eq:forward_lss}
    \begin{aligned}
        & \frac{dw}{dt} + f_u^* w + v = 0,  \quad \quad w(0) = 0,\;\;w(T) = 0,\\
        & w^Tf = -\alpha^2\eta, \\
        & \frac{dv}{dt} - f_u v -f_s - \eta f = 0.
    \end{aligned}
\end{equation}
The adjoint of least squares shadowing can be derived by taking into account the sensitivity of the functional \cref{eq:functional_sensitivity}. Using Lagrange multipliers $r$, $\psi_2$ and $\psi$, the sensitivity can be computed as:
\begin{equation}
\label{eq:lagrangemult}
\begin{aligned}
    \frac{d \bar{J}}{ds} =  & \frac{1}{T} \int_0^T J_u v + J_s + \eta (J - \bar{J}) dt\\
    &- \frac{1}{T} \int_0^T r^T \left( \frac{dw}{dt} + f_u^* w + v  \right)dt\\
    & - \frac{1}{T} \int_0^T \psi_2 \left( w^Tf + \alpha^2\eta   \right)dt\\
    & - \frac{1}{T} \int_0^T \psi^T \left( \frac{dv}{dt} - f_u v -f_s - \eta f   \right)dt, 
\end{aligned}
\end{equation}
where the last three terms on the right-hand-side are zero from \cref{eq:forward_lss}. Performing integration-by-parts to eliminate $v$, $\eta$ and $w$ yields the sensitivity:
\begin{equation}
    \label{eq:adjoint_sensitivity}
    \frac{d \bar{J}}{ds} = \lim_{T\to\infty} \frac{1}{T} \int_0^T \left(J_s + \psi^Tf_s \right) dt,
\end{equation}
with the adjoint equations
\begin{equation}
\label{eq:adjoint_eq_pre}
\begin{aligned}
    & \frac{d \psi}{dt} + f_u^* \psi + J_u = r, \quad \quad \psi(0) = 0,\;\;\psi(T) = 0, \\
    & \alpha^2 \psi_2 = \psi^T f + J-\bar{J}, \\
    & \frac{dr}{dt} - f_u r = \psi_2 f.
\end{aligned}
\end{equation}
By eliminating $\psi_2$, \cref{eq:adjoint_eq_pre} can be expressed as \cite{thakur_nadarajah_lss}:
\begin{subequations}
\label{eq:lss_adjoint}
\begin{align}
    & \frac{d \psi}{dt} + f_u^* \psi + J_u = r, \quad \quad \psi(0) = 0,\;\;\psi(T) = 0 \label{eq:lss_adjoint_a}\\
    & \frac{dr}{dt} - f_u r = \frac{1}{\alpha^2} \left(\psi^T f + J - \bar{J} \right) f.  \label{eq:lss_adjoint_b}
\end{align}
\end{subequations}

From the theory of dynamical systems \cite{ni_adjoint_arxiv}, it is known that there exists an adjoint shadowing direction $\psi^\infty$ such that
\begin{enumerate}
    \item $\psi^\infty(t)$ is bounded $\forall t\geq 0$.
    \item $\psi^\infty$ satisfies the usual adjoint equation without the homogeneous terminal condition:
    \begin{equation}
\label{eq:conventional_adjoint}
    \frac{d\psi^\infty}{dt} + f_u^* \psi^\infty + J_u = 0,
\end{equation}
\item $\frac{1}{T}\int_0^T \psi^{\infty T}f = 0$. 
    
\end{enumerate}

If $\psi(t)$ is the solution to the adjoint LSS \Cref{eq:lss_adjoint}, we denote the error $e(t) = \psi(t) - \psi^\infty(t)$. Then, we have the following results:
\begin{theorem}[{\cite[Corollary 6.8]{thakur_nadarajah_lss}}]
    $e(t) \in H^1$ i.e.
    \begin{equation}
        \lim_{T\to\infty} \int_0^T \left(e(t)^Te(t) + \frac{de}{dt}^T\frac{de}{dt}\right) dt < \infty
    \end{equation}
\end{theorem}

\begin{theorem}[{\cite[Theorem 6.10]{thakur_nadarajah_lss}}]
     The solution to the adjoint LSS equation \cref{eq:lss_adjoint} exists and is unique.
\end{theorem}

\begin{theorem}[{\cite[Theorem 6.12]{thakur_nadarajah_lss}}]
The sensitivity $\frac{d\bar{J}}{ds}$ from the adjoint LSS \cref{eq:lss_adjoint} converges to the true adjoint shadowing sensitivity at $\mathcal{O}\left(\frac{1}{\sqrt{T}}\right)$.
\end{theorem}

\begin{theorem}[{\cite[Proposition 6.14]{thakur_nadarajah_lss}}]
\label{thm:lss_adjoint_last}
Consider a modification to the adjoint LSS \cref{eq:lss_adjoint}, given by
\begin{equation}
\label{eq:modified_adjoint_lss}
\begin{aligned}
    & \frac{d \psi}{dt} + f_u^* \psi + J_u = r, \quad \quad \psi(0) = \gamma_0,\;\;\psi(T) = \gamma_1, \\
    & \frac{dr}{dt} - f_u r = \frac{1}{\alpha^2} \left(\psi^T f + J - \bar{J} \right) f. 
\end{aligned}
\end{equation}
If $\exists C>0, C\in \mathbb{R}$ such that $\max\{\|\gamma_0\|,\|\gamma_1\|\}\leq C\;\; \forall T>0$, then the adjoint solution obtained from solving \cref{eq:modified_adjoint_lss} yields sensitivity that converges to the true shadowing sensitivity at $\mathcal{O}\left(\frac{1}{\sqrt{T}}\right)$.
\end{theorem}

We note that \Cref{thm:lss_adjoint_last} allows us to relax the homogeneous boundary conditions of the original adjoint LSS \cref{eq:lss_adjoint}, as long as the boundary conditions are bounded.

\section{The stabilized march approach}
\label{sec:stabilized_march}
The stabilized march approach \cite{ascher_bvp} is a well-known method to solve boundary value problems in ODEs. It breaks down the boundary value problem into a series of forward and backward marches. With \cref{thm:lss_adjoint_last}, one can use a special case of the modified adjoint of LSS \cref{eq:modified_adjoint_lss} to solve the boundary value problem via stabilized march. 

To that end, the following result from \cite{thakur_nadarajah_stabilized} is used:

\begin{theorem}[{\cite[Theorem 4.2]{thakur_nadarajah_stabilized}}]
\label{thm:stabilized_march_1}
    For each $T>0$, associate an adjoint solution $\psi_T(t)$ defined on $t\in[0\;T]$ that satisfies
    \begin{enumerate}
        \item $\frac{d\psi_T}{dt} + f_u^*\psi_T + J_u = 0$ on $t \in [0\;T]$.
        \item $\psi_T(T)^Tf(T) = \bar{J}-J(T)$.
        \item $\sup\limits_{T>0} \|\psi_T(0)\| < C$ and $\sup\limits_{T>0} \|\psi_T(T)\| < C$, where $0<C<\infty$ is a constant independent of $T$. 
    \end{enumerate}
    Then,
    \begin{equation*}
        \bigg| \frac{d\bar{J}}{ds}\bigg|_{\text{true}} -\frac{1}{T} \int_0^T \left(\psi_T^Tf_s + J_s \right) dt \bigg| \to 0  
    \end{equation*}
    at $\mathcal{O}\left(\frac{1}{\sqrt{T}}\right)$.
\end{theorem}
\Cref{thm:stabilized_march_1} is obtained from \Cref{thm:lss_adjoint_last}. The adjoint boundary conditions can further be made more specific:
\begin{theorem}[{\cite[Theorem 4.4]{thakur_nadarajah_stabilized}}]
   \label{thm:stabilized_march_2a_T}
    Let $n_{u}$ be the dimension of the unstable subspace. For $T>0$, let $h_T$ be a vector satisfying $h_T^Tf(T) = \bar{J} - J(T)$, $\sup\limits_{T>0} \|h_T\| \leq c_h < \infty$, and let $Q_T^+$ be the orthonormal matrix whose columns span the unstable adjoint subspace at time $t=T$. Then, $\exists a_T \in \mathbb{R}^{n_u}$ such that $\psi_T(t)$, with the terminal condition $\psi_T(T) = Q_T^+a_T + h_T$, satisfies the hypothesis of \Cref{thm:stabilized_march_1}. Hence, the sensitivity computed using $\psi_T$ converges to the correct sensitivity at $\mathcal{O}\left(\frac{1}{\sqrt{T}}\right)$.   
\end{theorem}
The next result specifies a choice of $h_T$ that satisfies the requirement of \Cref{thm:stabilized_march_2a_T}, though there might be other possible choices.

\begin{theorem}[{\cite[Theorem 4.5]{thakur_nadarajah_stabilized}}]
\label{thm:h_T_choice}
    Let $$h_T = \left( \bar{J}-J(T) \right)\frac{f(T)}{\|f(T)\|^2}.$$ Then, for a uniformly hyperbolic system, $\exists c_h>0$ such that $\sup\limits_{T>0} \|h_T\| \leq c_h < \infty$.
\end{theorem}

\Cref{thm:h_T_choice,thm:stabilized_march_2a_T} specify the boundary conditions for the adjoint LSS that reduce the system to a stabilized march and yield the correct shadowing sensitivity. From \Cref{thm:h_T_choice,thm:stabilized_march_2a_T}, one can therefore solve
\begin{equation}
\label{eq:adjoint_bcs}
\begin{aligned}
      &\frac{d\psi}{dt} + f_u^*\psi + J_u = 0 \quad t\in[0\;\;T] \\
      &\psi(T) = Q_T^+a_T + \left( \bar{J}-J(T) \right)\frac{f(T)}{\|f(T)\|^2} \\
      &a_0 = \sigma_0
\end{aligned}
\end{equation}
where $Q_t^+ \in \mathbb{R}^{n \times n_u}$ is a matrix whose columns span the unstable adjoint subspace at time $t$ and $\sigma_0 \in \mathbb{R}^{n_u}$ is a constant. $n_u$ is the dimension of the unstable subspace and, from the theory of uniformly hyperbolic dynamical systems, $n_u$ is a constant at all times. Since \cref{eq:adjoint_bcs} is a special case of the adjoint of LSS, the results regarding the existence, uniqueness, and convergence rate to the true sensitivity proven in \cite{thakur_nadarajah_lss} also apply to \cref{eq:adjoint_bcs}. \Cref{eq:adjoint_bcs} can be solved efficiently through stabilized march. We also note that an equation similar to \cref{eq:adjoint_bcs} had been suggested in \cite[Section 6.4]{Ni_backpropagation}, obtained using different arguments. 

In order to solve \Cref{eq:adjoint_bcs}, we use the standard stabilized march approach \cite[Section 4.4.3]{ascher_bvp}. 
We divide the time interval $[0\;\;T]$ into $K$ segments: $0 = t_0 <t_1<...<t_{K-1}<t_K=T$. On each segment $[t_{i-1},t_i]$, $i=K,..,1$, we express the adjoint solution using the principle of superposition:
\begin{equation}
\label{eq:adjoint_superposition}
    \psi(t) = Y_i(t)a_i + v_i(t), \quad t\in[t_{i-1},t_i]\quad i=K,..,1
\end{equation}
where $Y_i(t) \in \mathbb{R}^{n\times n_u}$ is a fundamental homogeneous solution that satisfies the homogeneous adjoint equation
\begin{equation}
\label{eq:hom_adjoint}
    \frac{dY_i(t)}{dt} + f_u^*Y_i(t) = 0, \quad Y_i(t_i) = Q_i, \quad t\in[t_{i-1},t_i], \quad i=K,..,1,
\end{equation}
and $v_i(t) \in \mathbb{R}^n$ is a particular solution satisfying
\begin{equation}
\label{eq:nonhom_adjoint}
  \frac{dv_i(t)}{dt} + f_u^*v_i(t) +J_u = 0, \quad v_i(t_i) = \gamma_i, \quad t\in[t_{i-1},t_i], \quad i=K,..,1.
\end{equation}
At $t=t_K=T$, we choose $Y_K(t_K) = Q_T^+$ and $v_K(t_K) = \left( \bar{J}-J(T) \right)\frac{f(T)}{\|f(T)\|^2}$. It can be seen from \cref{eq:adjoint_superposition} that these choices satisfy the boundary conditions on $\psi(t)$ as specified in \cref{eq:adjoint_bcs}. At $t=t_{i-1}$, we therefore have two representations of the adjoint solution $\psi$:
\begin{equation}
\label{eq:adjoint_continuity}
    \psi(t_{i-1}) = Y_i(t_{i-1})a_i + v_i(t_{i-1}) = Y_{i-1}(t_{i-1})a_{i-1} + v_{i-1}(t_{i-1}).
\end{equation}
The terminal conditions $Y_{i-1}(t_{i-1})$ and $v_{i-1}(t_{i-1})$ are chosen to ensure continuity of the solution. This can be done as follows: we compute the QR decomposition $Y_i(t_{i-1}) = Q_{i-1}R_{i-1}$ and set $Y_{i-1}(t_{i-1}) = Q_{i-1}$. The terminal value of $v_{i-1}$ is chosen to be
\begin{equation*}
    \gamma_{i-1} = \left(I-Q_{i-1}Q_{i-1}^T\right) v_i(t_{i-1}),
\end{equation*}
which makes $\gamma_{i-1}$ orthogonal to $Q_{i-1}$. We note that a similar procedure was applied in the non-intrusive least squares shadowing approaches \cite{nilss,nilsas,blonigan_adjoint_nilss} before solving the least squares minimization problem in the unstable subspace. 

Left multiplying $Q_{i-1}^T$ in the second equality in the continuity condition, \cref{eq:adjoint_continuity}, yields a relation between $a_i$ and $a_{i-1}$:
\begin{equation}
\label{eq:eqn_in_R}
    R_{i-1}a_i = b_{i-1} + a_{i-1}\quad i=1,..,K;
\end{equation}
where $b_{i-1} = -Q_{i-1}^Tv_i(t_{i-1})$ and
$a_0 = \sigma_0$, with $\sigma_0$ being any fixed vector. In the current work, we set it to $\sigma_0=0$. The unknowns $a_1,a_2,\dots,a_K$ can then be solved sequentially from $i=1$ through $K$ using \cref{eq:eqn_in_R}.
Since each $R_{i-1}$ is upper triangular, the linear system in \cref{eq:eqn_in_R} can be solved directly by backward substitution. The implementation of the stabilized march approach is presented in \cref{alg:m_equals_nu}.

\begin{algorithm}
\caption{Adjoint shadowing march \cite{thakur_nadarajah_stabilized}.}
\label{alg:m_equals_nu}
\begin{algorithmic}[1]
\STATE{Set integration time $T$ and the spin-up times $T_{0i}$ and $T_{0f}$.

\textbf{Primal solve:}}
\STATE{Choose a random initial condition $u_{-1}$ and solve the primal equation from $t=-T_{0i}$ to $t=0$ to get $u_0$ on the attractor.}
\STATE{Solve the primal equation from $t=0$ to $t=T+T_{0f}$ and save the primal solution at all time steps or at discrete checkpoints of time. 

\textbf{Adjoint solve:}}
\STATE{Choose a random matrix $W\in\mathbb{R}^{n\times n_u}$ such that the set of its columns and $f(T+T_{0f})$ is linearly independent. Compute $QR$ decomposition of the augmented matrix $[f(T+T_{0f}),\;W]$ and remove the first column of $Q$ to get $\tilde{Q}$.}
\STATE{Solve the homogeneous adjoint equation \cref{eq:hom_adjoint} from $t=T+T_{0f}$ to $t=T$ with the terminal condition $\tilde{Q}$ and factorizations at segments of length $\Delta T$. Save the $Q$ of the final homogeneous adjoint at $t=T$ as $Q_K$. }
\STATE{
Set $\gamma_K = \left(\bar{J}-J\right)\frac{f(T)}{\|f(T)\|^2}$.
}
\FOR{$i=K,K-1,..,1$}
\STATE{Set $Y_i(t_i) = Q_i$. Integrate \cref{eq:hom_adjoint} backward in time until $t=t_{i-1}$. Compute the QR decomposition $Y_i(t_{i-1}) = Q_{i-1}R_{i-1}$ and save $Q_{i-1}$ and $R_{i-1}$.}
\STATE{Set $v_i(t_i) = \gamma_i$ and integrate \cref{eq:nonhom_adjoint} backward in time until $t=t_{i-1}$.}
\STATE{Save $b_{i-1} = -Q_{i-1}^Tv_i(t_{i-1})$.}
\STATE{Set $\gamma_{i-1} = v_i(t_{i-1}) + Q_{i-1}b_{i-1}$.}
\STATE{Save $d_i = \int_{t_{i-1}}^{t_i} Y_i(t)^Tf_s(t)dt$ and $h_i = \int_{t_{i-1}}^{t_i} v_i(t)^Tf_s(t)dt $.}

\ENDFOR

\STATE{Set $a_0=0$.}
\FOR{$i=1,2,..,K$}
\STATE{Solve the upper triangular linear system, $R_{i-1}a_{i} = a_{i-1}+b_{i-1}$, for $a_i$ by backward substitution.}

\ENDFOR

\textbf{Compute sensitivity:}

\STATE{
Sensitivity $\frac{d\bar{J}}{ds} = \frac{1}{T}\left(\sum\limits_{i=1}^K \left(a_i^Td_i + h_i\right) + \int_0^T J_s dt\right)$
}
\RETURN $\frac{d\bar{J}}{ds}$
\end{algorithmic}
\end{algorithm}
\section{Hybrid NILSS and stabilized march approach}
\label{sec:hybrid_stabilized_march}
Since the dimension of the unstable adjoint subspace $n_u$ is seldom known, we guess $m$ such that $m\geq n_u$. The algorithm described below works only for $m\geq n_u$. On the other hand, if $m<n_u$, the algorithm below would diverge, since not all the unstable modes have been captured.

One solves for the first $m$ modes of the adjoint subspace, $Y$, by solving the adjoint homogeneous equation, 
\begin{equation}
\label{eq:homadjoint}
\frac{dY}{dt} + f_u^*Y(t) = 0,    
\end{equation}
backward in time and performing QR-factorizations after certain segments of time to prevent $Y(t)$ from becoming ill-conditioned \cite{ascher_bvp}. Here, $Y \in \mathbb{R}^{n\times m}$. The time required for the columns of $Y$ to span the first $m$ adjoint subspace depends on the magnitude of the Lyapunov exponents, with the modes corresponding to the low-magnitude Lyapunov exponents converging the slowest. For the stabilized march approach described in the previous section, we need $Q_T^+$ to be reasonably accurate before commencing the algorithm. Hence, if some of the positive Lyapunov exponents have a small magnitude, the approach could be expensive. On the other hand, NILSS and NILSAS \cite{nilss,nilsas} do not require that the matrix of homogeneous solutions span the subspaces at the initial or the terminal condition. It solves a minimization problem while evolving the homogeneous solutions, which ultimately converge to the vectors spanning the Lyapunov subspaces at a subsequent time. Hence, if one could use the stabilized march for the Lyapunov subspaces corresponding to the exponents of high magnitude, while using least-squares minimization for the lower-magnitude modes, one could reduce the computational cost of finding the adjoint solution. The hybrid approach presented in this section does this and reduces the size of the KKT system used in the least-squares minimization, while preserving the benefit of stabilized march for the Lyapunov exponents of high magnitude.

 To commence the approach, we choose an orthonormal matrix $Q_{T + T_0} \in \mathbb{R}^{n\times m}$ such that $Q_{T+T_0}^Tf(T+T_0) = 0$ and run \cref{eq:homadjoint} from $T + T_0$ to $T$, with $Y(T+T_0) = Q_{T+T_0}$, performing QR-factorizations between segments. The result, $Q_T$, contains an approximation of $Q_T^+$ and, if $m>n_u$, it also contains the neutral and a few stable modes. Having obtained $Q_T$, we can then divide the segment $[0\;\;T]$ into $K$ segments, $t_0 = 0 < t_1 < \cdots <t_K = T$ as in the previous section, and specify the adjoint solution in segment $i$ to be $\psi_i(t) = Y_i(t)a_i + v_i(t)$. Here, $a_i \in \mathbb{R}^{m}$ are the coefficients of the various modes of the adjoint solution. At each time segment $[t_{i-1},t_i]$, we solve for $Y_i$ backward in time using \cref{eq:homadjoint} and for $v_i(t)$ using the non-homogeneous adjoint equation $\frac{dv_i}{dt} + f_u^*v_i + J_u = 0$. At the edge of each segment, we compute the QR factorization $Y_i(t_{i-1}) = Q_{i-1}R_{i-1}$, set the terminal values for the next time segment as $Y_{i-1}(t_{i-1}) = Q_{i-1}$ and $v_{i-1}(t_{i-1})  = \left(I-Q_{i-1}Q_{i-1}^T\right) v_i(t_{i-1})$, as was also done in \cite{nilsas} to ensure the continuity: $\psi_{i-1}(t_{i-1}) = \psi_i(t_{i-1})$. Using the diagonals of the matrices $R_i$, we can compute the finite-time adjoint Lyapunov exponents as
\cite{benettin2}
\begin{equation}
\label{eq:compute_lyapunov_exponents}
    \lambda_j = \frac{1}{T} \sum_{i=1}^K \ln(|[R_{i-1}]_{jj}|) \quad j=1,\dots,m,
\end{equation}
which indicate the rate of growth or shrinkage of various modes. The Lyapunov exponents are ordered as $\lambda_1\geq \lambda_2 \geq\cdots\geq \lambda_m$. Choosing a small tolerance $\epsilon>0$, we form the following disjoint index sets:
\begin{equation}
\label{eq:index_sets}
\begin{aligned}
    &I_+ = \{j \in \{1,2,\cdots,m\} : \lambda_j > \epsilon\}, \\
    &I_0 = \{j \in \{1,2,\cdots,m\} : |\lambda_j| \leq \epsilon\}, \\ 
    &I_- = \{j \in \{1,2,\cdots,m\} : \lambda_j < -\epsilon\},
    \end{aligned}
\end{equation}

The stabilized march approach solves for $a_i$ through the marching equation as described in the previous section:
\begin{equation}
\label{eq:stabilizedmarch}
    R_{i-1}a_i = b_{i-1} + a_{i-1}\quad i=1,..,K,
\end{equation}
where $b_{i-1} = -Q_{i-1}^Tv_i(t_{i-1})$. Denoting the vectors $a_i^+ = \{a_{ij}\}_{j\in I^+}$, $a_i^0 = \{a_{ij}\}_{j\in I^0}$, $a_i^- = \{a_{ij}\}_{j\in I^-}$ and similarly for $b_i$ and the corresponding entries for the upper triangular matrix $R_i$, \cref{eq:stabilizedmarch} can also be written as:
\begin{equation}
            \begin{bmatrix}
        R_{i-1}^+ & R_{i-1}^{+0} & R_{i-1}^{+-} \\
        0 & R_{i-1}^0 & R_{i-1}^{0-} \\
        0 & 0 & R_{i-1}^-
    \end{bmatrix} \begin{bmatrix}
    a_i^{+} \\
    a_i^{0} \\
    a_i^-
    \end{bmatrix} = \begin{bmatrix}
    b_{i-1}^{+} \\
    b_{i-1}^{0} \\
    b_{i-1}^-
    \end{bmatrix} + \begin{bmatrix}
    a_{i-1}^{+} \\
    a_{i-1}^{0} \\
    a_{i-1}^-
    \end{bmatrix},  \quad \text{for } i=1,\dots,K,
\end{equation}
Since $R_i$ is upper-triangular, it can be seen that the $a_{ij}$, for $j \in I_-$, is independent of the indices $j \in I_0 \bigcup I_+$. Similarly, $a_{ij}$ for $j \in I_0$ is independent of $j \in I_+$. Therefore, we can solve for $a_i^-$ in a stable way through a rearrangement of \cref{eq:stabilizedmarch}:
\begin{equation}
    \label{eq:ai_s}
         a_{i-1}^{-} = R_{i-1}^{-}  a_{i}^{-} -  b_{i-1}^{-}, \quad i=K,\dots,1,
    \end{equation}
with $a_K^-$ as any user-specified constant. Since the subspaces corresponding to $j \in I_0$ converge slowly, we solve for $a_i^0 = \{a_{ij}\}_{j \in I_0}$ through the least-squares minimization problem, which can be seen as a modification of NILSS \cite{nilsas}:
\begin{equation}
\label{eq:minimization_problem}
\begin{aligned}
& \underset{a^0}{\text{minimize}} && \frac{1}{2}\sum_{i=1}^K a_i^{0T}a_i^0 \\
& \text{subject to} && R_{i-1}^0 a_i^0 = b_{i-1}^0 + a_{i-1}^0 - R_{i-1}^{0-} a_i^-, \quad i = 1, \ldots, K
\end{aligned}
\end{equation}
In \cref{eq:minimization_problem}, the objective function's Hessian is the identity, which is strictly positive definite. The constraint is linear in $a^0$, and the constraint matrix has full row rank. Hence, a unique solution $a^0$ exists to \cref{eq:minimization_problem}.

Having computed $a_i^-$ and $a_i^0$, one can then compute $a_i^+$ through the stabilized march:
\begin{equation}
    a_i^+ = [R_{i-1}^+]^{-1}\left(b_{i-1}^+ + a_{i-1}^+ - R_{i-1}^{+0}a_i^0 - R_{i-1}^{+-}a_i^-\right),\qquad i = 1,\cdots,K 
\end{equation}
with $a_0^+$ as any user-specified constant. Having computed $\{a_i\}_{i=1,...,K}$, one can then form the adjoint solution $\psi$ from \cref{eq:adjoint_superposition}. The algorithm described above yields a solution to the adjoint of LSS with bounded boundary conditions $\psi(0)$ and $\psi(T)$; hence the resulting sensitivity converges to the true shadowing sensitivity as $T\to \infty$ \cite{thakur_nadarajah_lss}. \Cref{alg:hybrid} summarizes the hybrid stabilized march algorithm. 

\begin{algorithm}
\caption{Hybrid NILSS-stabilized march.}
\label{alg:hybrid}
\begin{algorithmic}[1]
\STATE{Set integration time $T$ and the spin-up times $T_{0i}$ and $T_{0f}$. Choose a small tolerance $\epsilon>0$.

\textbf{Primal solve:}}
\STATE{Choose a random initial condition $u_{-1}$ and solve the primal equation from $t=-T_{0i}$ to $t=0$ to get $u_0$ on the attractor.}
\STATE{Solve the primal equation from $t=0$ to $t=T+T_{0f}$ and save the primal solution at all time steps or at discrete checkpoints of time. 

\textbf{Adjoint solve:}}
\STATE{Choose a random matrix $W\in\mathbb{R}^{n\times m}$ such that the set of its columns and $f(T+T_{0f})$ is linearly independent. Compute $QR$ decomposition of the augmented matrix $[f(T+T_{0f}),\;W]$ and remove the first column of $Q$ to get $\tilde{Q}$.}
\STATE{Solve the homogeneous adjoint equation \cref{eq:hom_adjoint} from $t=T+T_{0f}$ to $t=T$ with the terminal condition $Y(T+T_{0f})=\tilde{Q}$ and factorizations at segments of length $\Delta T$. Save the $Q$ of the final homogeneous adjoint at $t=T$ as $Q_K$. }
\STATE{
Set $\gamma_K = \left(\bar{J}-J\right)\frac{f(T)}{\|f(T)\|^2}$.
}
\FOR{$i=K,K-1,..,1$}
\STATE{Set $Y_i(t_i) = Q_i$. Integrate \cref{eq:hom_adjoint} backward in time until $t=t_{i-1}$. Compute the QR decomposition $Y_i(t_{i-1}) = Q_{i-1}R_{i-1}$ and save $Q_{i-1}$ and $R_{i-1}$.}
\STATE{Set $v_i(t_i) = \gamma_i$ and integrate \cref{eq:nonhom_adjoint} backward in time until $t=t_{i-1}$.}
\STATE{Save $b_{i-1} = -Q_{i-1}^Tv_i(t_{i-1})$.}
\STATE{Set $\gamma_{i-1} = v_i(t_{i-1}) + Q_{i-1}b_{i-1}$.}
\STATE{Save $d_i = \int_{t_{i-1}}^{t_i} Y_i(t)^Tf_s(t)dt$ and $h_i = \int_{t_{i-1}}^{t_i} v_i(t)^Tf_s(t)dt $.}

\ENDFOR

\textbf{Compute index sets}
\STATE{Compute the Lyapunov exponents $ \lambda_j = \frac{1}{T} \sum_{i=1}^K \ln(|[R_{i-1}]_{jj}|) \quad j=1,\dots,m$. They are automatically ordered as $\lambda_1\geq \lambda_2 \geq \cdots \lambda_m$. }
\FOR{$j=1,2,\cdots,m$}
\IF{$\lambda_j > \epsilon$}
\STATE{$j \in I_+ $}
\ELSIF{$|\lambda_j| \leq \epsilon$}
\STATE{$j \in I_0$}
\ELSE
\STATE{$j \in I_-$}
\ENDIF
\ENDFOR

\STATE{Split $a_i = [a_i^+,\; a_i^0,\; a_i^-]$, where $a_i^+ = \{a_{ij} : j \in I_+\}$. Similarly, split $R_i$ and $b_i$. }

\textbf{Backward march:}
\STATE{Set $a_K^- = 0$.}
\FOR{$i=K,K-1,...,1$}
\STATE{Solve $a_{i-1}^{-} = R_{i-1}^{-}  a_{i}^{-} -  b_{i-1}^{-}$.}
\ENDFOR

\textbf{Neutral least squares minimization}
\STATE{Solve the minimization problem to compute $a^0$: \begin{equation*}
\begin{aligned}
& \underset{a^0}{\text{minimize}} && \frac{1}{2}\sum_{i=1}^K a_i^{0T}a_i^0 \\
& \text{subject to} && R_{i-1}^0 a_i^0 = b_{i-1}^0 + a_{i-1}^0 - R_{i-1}^{0-} a_i^-, \quad i = 1, \ldots, K
\end{aligned}
\end{equation*}}

\textbf{Forward march:}

\STATE{Set $a^+_0=0$.}
\FOR{$i=1,2,..,K$}
\STATE{Solve $a_i^+ = [R_{i-1}^+]^{-1}\left(b_{i-1}^+ + a_{i-1}^+ - R_{i-1}^{+0}a_i^0 - R_{i-1}^{+-}a_i^-\right)$.}

\ENDFOR

\textbf{Compute sensitivity:}

\RETURN $\frac{d\bar{J}}{ds} = \frac{1}{T}\left(\sum\limits_{i=1}^K \left(a_i^Td_i + h_i\right) + \int_0^T J_s dt\right)$
\end{algorithmic}
\end{algorithm}

\subsection{Remark on the computational cost}
\label{subsec:computational_cost}
With $n_u$ known, the stabilized march approach in \cref{alg:m_equals_nu} solves $n_u$ homogeneous and $1$ non-homogeneous adjoint equations, along with the primal governing equation. This cost is similar to that of the existing NILSS and NILSAS approaches.

On the other hand, each $n_u \times n_u$ triangular solve in the stabilized march approach involves $n_u^2$ operations for backward substitution, along with $n_u$ operations to add the right-hand side of \cref{eq:eqn_in_R}. Therefore, the total cost of solving the linear system with the stabilized march approach is $K(n_u^2+n_u)$, where $K$ is the number of segments for QR decompositions.      

Least squares minimization-based approaches, such as NILSS and NILSAS, require solving a KKT linear system. Each matrix-vector product with the KKT matrix involves at least $K$ matrix-vector products with dense matrices of size $n_u \times n_u$, $2(K-1)$ matrix-vector products with upper triangular matrices $R_i$ and $2n_u(K-1)$ additions \cite{nilsas}. Hence, the operation count of a single KKT matrix-vector product is $4Kn_u^2 + 2n_u(K-1)$. If $N_{\text{iter}}$ matrix-vector products are required to solve the KKT system, the total cost would be $N_{\text{iter}}\left(4Kn_u^2 + 2n_u(K-1)\right)$, with $N_{\text{iter}}$ depending on the conditioning of the KKT system. Since $K\geq 1$ and $n_u \geq 1$, we note that even in the extreme case of $N_{\text{iter}}=1$, the cost of solving the linear system with the stabilized march is significantly less than that of solving the minimization problem. 

Let $n$ be the dimension of the problem. For most cases, $n_u << n$. For the standard LSS approach \cite{wang_lss}, one solves a KKT system of size $n \times N_{\text{steps}}$, where $N_{\text{steps}}$ is the number of time steps. Approaches such as the multiple shooting shadowing (MSS) \cite{blonigan_mss} use checkpointing and reduce the size of the KKT system to $n \times K$. Hence, the cost of the MSS approach is $n/n_u$ times the cost of the NILSS, while the cost of the standard LSS is expected to be $n/n_u \times \Delta T/\Delta t$ times the cost of the NILSS. 

For the hybrid stabilized march approach, let $n^{\pm}$ be the modes solved through stabilized march and $n^0$ be the modes solved through the least-squares minimization. The above analysis shows that the cost of the stabilized march portion of the algorithm would be $K((n^{\pm})^2+n^{\pm})$, while that of the least-squares minimization with $n^0$ modes would be $N_{\text{iter}}\left(4K(n^{0})^2 + 2n^0(K-1)\right)$. Hence, the total cost of the hybrid stabilized march approach is expected to be between that of the stabilized march and the NILSS.  

\section{Numerical test cases}
\label{sec:numerical_test_cases}
The current section presents test cases where we use different modes for least-squares optimization and stabilized march to compute the sensitivity for one- and three-dimensional chaotic PDEs. We refer to the number of elements in $I_0$ as the number of optimization modes and the number of elements in $I_+ \bigcup I_-$ as the number of modes for stabilized march. We compare the cost of computing $\{a_i\}_{i=1,...,K}$ with various modes of optmization/stabilized march.

\subsection{Kuramoto-Sivashinsky equation}
We use the modified version of the Kuramoto-Sivashinsky (KS) equation from \cite{blonigan_ks}:
\begin{equation}
\label{eq:ks}
    \frac{\partial u}{\partial t} = -(u+s)\frac{\partial u}{\partial x} - \frac{\partial^2u}{\partial x^2} - \frac{\partial^4u}{\partial x^4} \quad \quad x\in[0\;\;L],
\end{equation}
with $L=128$ and $s=0$. The following boundary conditions specified in \cite{blonigan_ks} are used to make the PDE ergodic:
\begin{equation}
    u(0,t) =  u(L,t) = 0\quad\quad {\frac{\partial u}{\partial x}}_{|{x=0}} = {\frac{\partial u}{\partial x}}_{|{x=L}} = 0 
\end{equation}

The functional of interest is the time average of the mean solution:
\begin{equation}
    \bar{J}(s) = \lim_{T\to\infty}\frac{1}{T}\int_0^T \left(\frac{1}{L}\int_0^L u(x,t)dx \right)dt
\end{equation}
and we are interested in computing the sensitivity $\frac{d\bar{J}}{ds}$.
Spatial discretization is carried out using the finite-difference scheme described in \cite{blonigan_ks}, and temporal integration of the primal and adjoint equations is carried out using the third-order explicit Runge–Kutta scheme in \cite{ralston_rk3}, which is known to have a minimum local error bound. The adjoint solution is evolved using the discrete adjoint of the Runge-Kutta method, as outlined in \cite[Appendix]{thakur_nadarajah_stabilized}.

\begin{figure}
    \centering
    \includegraphics[scale=0.6,trim={5cm 0 0 0},clip]{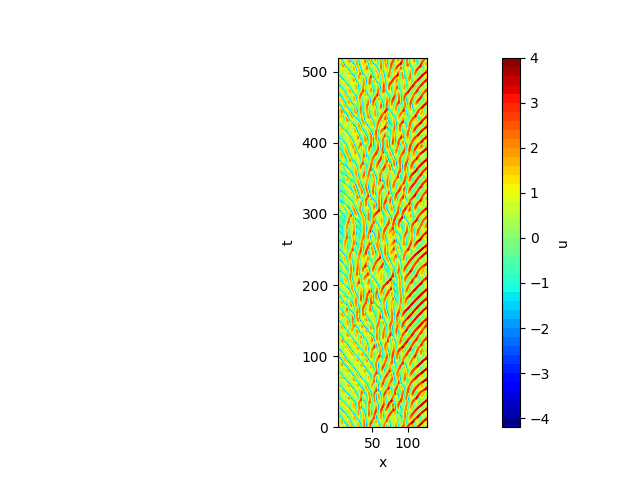}
    \caption{Primal solution $u$ of the KS equation.}
    \label{fig:primal_ks}
\end{figure}

\begin{figure}
    \centering
    \includegraphics[scale=0.6,trim={5cm 0 0 0},clip]{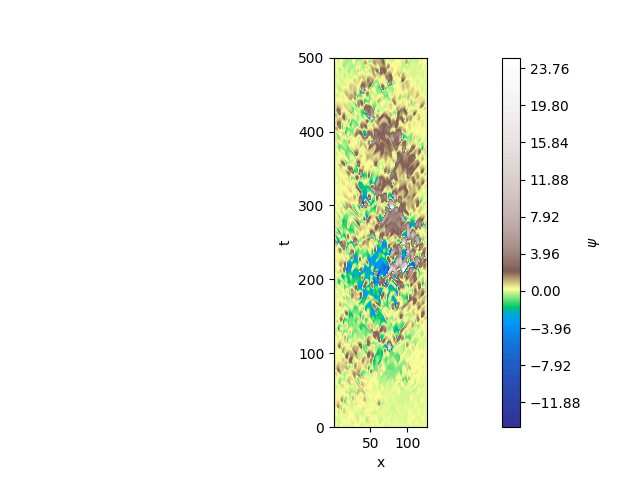}
    \caption{Adjoint solution $\psi$ of the KS equation computed by the stabilized march.}
    \label{fig:adjoint_ks}
\end{figure}

Hybrid stabilized march was run on a grid of $\Delta x=1.0$ and $\Delta t = 0.01$, with 127 grid points. QR decompositions were carried out at segments of length $\Delta T = 1.0$. Spin-up times were chosen to be $T_{0i}=1000$ to get the primal solution on the attractor and $T_{0f}=100$ to compute the terminal homogeneous adjoint solution $Q_T$.  Sensitivities were computed using $m=100$ homogeneous adjoint solutions. There are around 14 positive Lyapunov exponents for this test case. \Cref{fig:primal_ks,fig:adjoint_ks} show the primal and the adjoint solutions for the KS equations.


We compare the computational time required for the hybrid stabilized march approach in \Cref{table:compare_computational_memory_and_time}, with respect to the different numbers of modes used for optimization and stabilized march. Specifically, the table shows the CPU time required for computing the coefficients $\{a_i\}_{i=1,...,K}$. As seen, the computational cost for solving for $\{a_i\}_{i=1,...,K}$ reduces as more modes are solved through the stabilized march.

Next, we look at the memory required to solve for $\{a_i\}_{i=1,...,K}$ with various optimization modes. \Cref{table:compare_computational_memory_and_time} also shows the memory required. The required memory significantly increases with the number of optimization modes, primarily due to the cost of solving the resulting KKT system.   

\begin{table}
    \centering
    \caption{Computational time (in seconds) and memory (in megabytes) for the stabilized march approach on the Kuramoto-Sivashinsky equations with various modes for optimization, out of a total of 100 modes. The remaining modes are solved using the stabilized march.}
    \label{table:compare_computational_memory_and_time}
    \begin{tabular}{|c|c|c|c|}
        \hline
         \parbox{4.2cm}{\textbf{Number of modes used in least-squares minimization}} & \textbf{CPU time (s) to solve for $\{a_i\}_{i=1}^K$} & \textbf{Memory (MB) to solve for $\{a_i\}_{i=1}^K$} & \textbf{Sensitivity}\\
        \hline
        0 & 0.66 & 0.04 & -0.91  \\
        \hline
        5 & 0.69 & 1.92 & -0.99  \\
        \hline
        10 & 0.7 & 5.26 & -0.95  \\
        \hline
        20 & 0.73 & 16.14 & -0.93 \\
        \hline
        30 & 0.89 & 32.6 & -0.95\\
        \hline
        40 & 1.14 & 54.71 & -1.003 \\
        \hline
        50 & 1.52 & 82.47 & -1.004 \\
        \hline
        60 & 1.9 & 115.9 & -1.01 \\
        \hline
        70 & 2.36 & 154.89 & -1.009 \\
        \hline
        80 & 3.2& 199.57 & -1.006 \\
        \hline
        90 & 3.87 & 249.75 & -1.008 \\
        \hline
        100 & 4.7 & 305.76 & -1.004 \\
        \hline
    \end{tabular}
\end{table}

In order to ascertain the effects of using different adjoint spin-up times $T_{0f}$ in \cref{alg:hybrid}, we compute sensitivities for different $T_{0f}$ and modes of optimization, with the result shown in \Cref{table:Tof}. For small $T_{0f}$, such as $T_{0f} = 5 s$ in \Cref{table:Tof}, the sensitivity computed using the stabilized march with 0 modes is not accurate as the Lyapunov subspaces have not converged. On the other hand, for the same $T_{0f}$, using $50$ optimization modes recovers the sensitivity close to the expected sensitivity of $-1$. This shows that for small $T_{0f}$, it is important to compute a few modes through the least-squares minimization.

\begin{table}
    \centering
    \caption{Sensitivities computed using the hybrid stabilized march with various optimization modes and adjoint spin-up times $T_{0f}$.}
    \label{table:Tof}
    \begin{tabular}{|c|c|c|c|c|c|}
        \hline
        \diagbox{\textbf{Modes}}{$\bm{T_{0f}}$} & 5 s & 10 s & 50 s & 100 s & 200 s \\
        \hline
        0 & 1.34 & -1.12 & -1.13 & -0.91 & -0.95  \\
        \hline
        20 & 0.28 & -1.09 & -0.94 & -0.93 & -0.96 \\
        \hline
        50 & -0.89 & -0.97 & -0.99 & -1.004 & -0.999 \\
        \hline
        80 & -0.99 & -0.99 & -1.01 & -1.01 & -1.01\\
        \hline
        100 & -1.03 & -1.0 & -1.004 & -1.004 & -1.003\\
        \hline
    \end{tabular}
\end{table}

Next, we compare the sensitivities for various discretizations. For all these discretizations, we use $50$ optimization modes and compute the remaining modes through stabilized march. \Cref{table:dt_convergence} shows the sensitivities computed for various time steps, with a fixed grid size of 127 nodes, while \Cref{table:dx_convergence} computes the sensitivities for various grids. We used fixed values of $T=250$, $T_{0f} = 100$ and $\Delta T = 1.0$ for all the runs. As seen from \Cref{table:dt_convergence,table:dx_convergence}, the sensitivities are close to $-1.0$ for all the discretizations. We note, however, that the computed sensitivity has an uncertainty due to the use of a finite time $T$. Hence, while we expect the sensitivity to be close to $-1.0$, we do not expect convergence as the discretization is refined.   

\begin{table}
\caption{Sensitivity computed for various time steps $\Delta t$, using $50$ optimization modes.}
    \centering
    \begin{tabular}{|c|c|}
    \hline
        $\bm{\Delta t}$ & \textbf{Sensitivity}  \\
         \hline 
         0.01 & -1.004 \\
         \hline
         0.005 & -0.96 \\
         \hline
         0.0025 & -0.97 \\
         \hline
         0.00125 & -0.93 \\
         \hline
    \end{tabular}
    \label{table:dt_convergence}
\end{table}

\begin{table}
\caption{Sensitivity computed for various grids, using $50$ optimization modes.}
    \centering
    \begin{tabular}{|c|c|}
    \hline
        \textbf{Number of grid nodes} & \textbf{Sensitivity}  \\
         \hline 
         127 & -1.004 \\
         \hline
         255 & -0.9 \\
         \hline
         511 & -0.995 \\
         \hline
    \end{tabular}
    \label{table:dx_convergence}
\end{table}

\section{Chaotic flow over a three-dimensional cylinder}
The compressible Navier-Stokes equations are solved over a three-dimensional cylinder of diameter 1. We use the free stream Reynolds number of $Re_\infty = 1000$, Mach number $M_\infty = 0.093$, $Pr = 0.71$ and $T_\infty = 283K$, similar to the test case in \cite{nilsas}. NS equation is non-dimensionalized with respect to the free-stream values, with the velocity being non-dimensionalized with respect to the free-stream velocity. We discretize the PDE using the non-linearly stable flux reconstruction (NSFR) scheme \cite{alex_nsfr}, along with the entropy-stable BR2 discretization of the viscous terms \cite{thakur_nadarajah2026weight}. Time advancement is performed using the third-order explicit Runge-Kutta method. A no-slip boundary condition is imposed on the wall, and a Riemann invariant boundary condition is used at the far-field, which is located 30 units away from the center of the cylinder. Periodic boundary conditions were used along the spanwise direction, with a spanwise width of 2 units. The test case was run with $p=2$ and $10,080$ elements. We used McGill Computational Aerodynamics' open-source in-house code, PHiLiP \cite{doug} to run this case, which uses deal.II \cite{dealii} as the finite-element library. For this test case, we computed the sensitivity of the drag coefficient with respect to $Re_\infty$.

\begin{figure}
    \centering
    \includegraphics[width=0.5\linewidth]{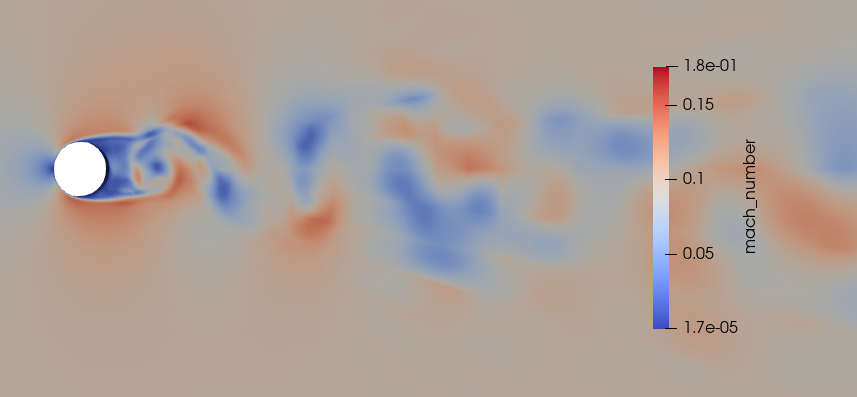}
    \caption{Primal solution}
    \label{fig:cyl_primal}
\end{figure}

\begin{figure}
    \centering
    \includegraphics[width=0.6\linewidth]{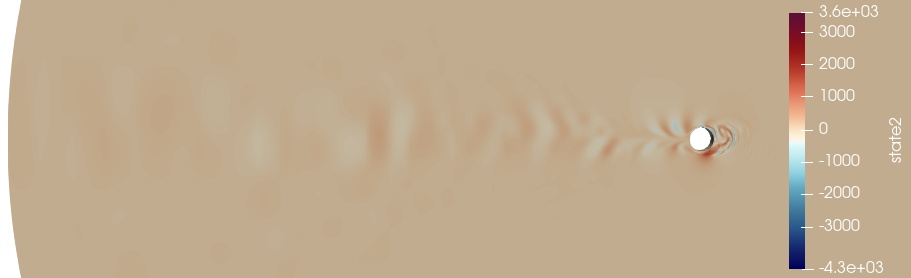}
    \caption{Adjoint solution computed using the stabilized march.}
    \label{fig:cyl_adjoint}
\end{figure}

A time step of $\Delta t = 0.0002$ was used, and the primal solution was evolved until $190$ s to get the solution on the attractor. Then, an additional $110$ s were run to compute the trajectory for stabilized march. The spin-up time to compute $Q_T$ was chosen as $10$ s, and the stabilized march was run for $100$ s. The length of the segments for QR-factorization was chosen as $\Delta T = 1$ s, to ensure that the columns in the homogeneous adjoint solution $Y$ are linearly independent. Solutions were stored at discrete checkpoints during the primal run and were reconstructed by running the primal solver to obtain the solution between the checkpoints. The test case had around 12 positive Lyapunov exponents, and we chose the total number of modes as $m=15$. To improve computational efficiency, we computed $f_u^*\psi$ occurring in the adjoint equation directly using automatic differentiation in a matrix-free approach. \Cref{fig:cyl_primal,fig:cyl_adjoint} shows the primal and the adjoint solution for the test case. 

\Cref{table:compare_computational_memory_and_time_cylinder} compares the computational time and memory for solving for the unknown coefficients $\{a_i\}_{i=1,...,K}$ with different modes for optimization. The table shows that the computational cost reduces significantly as more modes are solved through the stabilized march. Finite difference was also used to compute the sensitivity of the drag coefficient with respect to the free-stream Reynolds number, yielding a value of $10^{-3}$.  

\begin{table}
    \centering
    \caption{Computational time (in seconds) and memory (in megabytes) for the stabilized march approach on the three-dimensional cylinder with various modes for optimization, out of a total of 15 modes. The remaining modes are solved using the stabilized march.}
    \label{table:compare_computational_memory_and_time_cylinder}
    \begin{tabular}{|c|c|c|c|}
        \hline
        \parbox{4.2cm}{\textbf{Number of modes used in least-squares minimization}} & \textbf{CPU time (s) to solve for $\{a\}_{i=1}^K$} & \textbf{Memory (MB) to solve for $\{a_i\}_{i=1}^K$} & \textbf{Sensitivity}\\
        \hline
        0 & 0.0162 & 0.04 & $-7.3 \times 10^{-5}$  \\
        \hline
        2 & 0.0194 & 0.23& $-2.4 \times 10^{-4}$  \\
        \hline
        4 & 0.0223 & 0.55 & $-3.7 \times 10^{-4}$  \\
        \hline
        6 & 0.0281 & 0.95 &  $-3.0 \times 10^{-4}$ \\
        \hline
        8 & 0.0351 & 1.45 & $-5.5 \times 10^{-4}$\\
        \hline
        10 & 0.0405 & 2.04 & $-9.0 \times 10^{-4}$\\
        \hline
        12 & 0.0524 & 2.73& $-1.0 \times 10^{-3}$\\
        \hline
        15 & 0.0668 & 3.90 & $-5.7 \times 10^{-4}$\\
        \hline
    \end{tabular}
\end{table}

\section{Conclusion}
The least squares shadowing (LSS) is a mathematically sound approach to computing sensitivities of chaotic flows. While the original LSS \cite{wang_lss} could be expensive for systems with large degrees of freedom, approaches have been subsequently developed to reduce the size of the KKT system. The NILSS \cite{nilss,nilsas} method performs minimization in the unstable subspace. It does not require an accurate computation of the unstable subspace at the beginning of the algorithm. The stabilized march approach \cite{thakur_nadarajah_stabilized} is another technique to reduce the cost of LSS and NILSS, which efficiently solves a modified boundary value problem through marching. The approach is based on the results in \cite{thakur_nadarajah_lss}, which permit modifications in the adjoint boundary conditions. However, the stabilized march approach requires an accurate computation of the unstable subspace before commencing the marching algorithm.

In the current work, we developed a hybrid of NILSS and the stabilized march approach. The stabilized march approach was applied to the modes with high magnitudes of Lyapunov exponents, for which the corresponding subspaces are expected to converge faster. On the other hand, the adjoint modes corresponding to the subspaces with a lower magnitude of Lyapunov exponents were solved using a least-squares minimization problem. This led to solving the minimization problem with a KKT system of smaller dimension, while preserving the efficiency of the stabilized march for modes with high Lyapunov exponents. The resulting hybrid approach was applied to one- and three-dimensional chaotic test cases and showed a significant reduction in the cost. 

We note that, in the current paper, the cost of computing the adjoint solution did not account for computing various subspaces by evolving the homogeneous adjoint solution. As observed in \cite{blonigan_adjoint_nilss}, solving the homogeneous adjoint modes is of a significant cost for both the NILSS and the stabilized march approach. Hence, approaches such as reduced-order modelling and physics-informed neural networks could be explored in the future for a lower-dimensional approximation of the subspaces. Another drawback of the current shadowing-based approaches is the increase in cost proportional to the number of unstable modes, which could be large for cases with high Reynolds numbers. Hence, better approaches to approximating the unstable subspace need to be developed. It has been observed that the sensitivities from shadowing-based approaches might not be accurate for certain dynamical systems \cite{blonigan_ks}. This is because the shadowing-based sensitivity neglects the unstable contribution \cite{chandramoorthy_efficient_linear_response,ni_fast} from the classical linear response \cite{ruelle_diff_of_srb}. However, shadowing-based approaches have been shown to be accurate for several aerodynamic test cases of practical interest \cite{blonigan_airfoil,nilsas,ashley_hicken_fourier,hicken_chaos}. Shadowing-based sensitivities need to be explored for various other aerodynamic test cases to establish the sufficiency of shadowing contribution to sensitivity analysis.

\bibliography{references}

\end{document}